\documentclass[sigconf,nonacm]{acmart}

\usepackage{hyperref}
\usepackage{enumitem}
\usepackage{nicefrac}
\usepackage{multirow}
\usepackage{color}
\usepackage{import}
\usepackage{bm}
\usepackage{subfigure}
\usepackage{adjustbox}
\usepackage{array}
\usepackage{balance}
\usepackage{threeparttable}
\usepackage[ruled,vlined,linesnumbered]{algorithm2e}

\makeatletter
\expandafter\patchcmd\csname\string\author\endcsname
  {\IfSubStr{\detokenize{#2}}{,}{\ClassWarning{\@classname}{Do not put several authors in the same \string\author\space macro!}}{}}{}{}{}
\makeatother

\begin{document}

\title{
  AQSpike: Efficient FPGA Hardware Generation for Spiking Neural Networks
}

\author{Chang Sun, Maria Spiropulu}
\affiliation{%
  \institution{California Institute of Technology}
  \city{Pasadena}
  \state{California}
  \country{USA}
}
\email{{chsun, smaria}@caltech.edu}

\author{Zehuan Zhang, Michael Chenxu Li, Wayne Luk}
\affiliation{%
  \institution{Imperial College London}
  \city{London}
  \country{UK}
}
\email{{zehuan.zhang22, michael.c.li23, w.luk}@imperial.ac.uk}

\author{Qibin Liu}
\affiliation{%
  \institution{SLAC National Accelerator Laboratory}
  \city{Menlo Park}
  \state{California}
  \country{USA}
}
\email{qibin.liu@cern.ch}

\author{Jiangze Meng, Jiayang Li, Zhiqiang Que}
\affiliation{%
  \institution{University of Bristol}
  \city{Bristol}
  \country{UK}
}
\email{{ca23205, jiayang.li, z.que}@bristol.ac.uk}

\renewcommand{\shortauthors}{Sun et al.}

\newcommand{\fmax}{$\mathrm{F}_\mathrm{max}$}

\begin{abstract}

  Spiking neural networks (SNNs) are attractive for efficient and low-latency inference on FPGAs, but their recurrent dynamics pose challenges for both numerical optimization and hardware implementation. Quantization errors can alter neuron-state evolution and spike timing, while temporal mapping requires balancing latency, throughput, and resource utilization.
  This work presents AQSpike, an open-source training-to-FPGA framework that connects learned heterogeneous precision to bit-exact, structure-aware RTL generation. AQSpike learns fine-grained fixed-point representations for synaptic weights and neuron states within recurrent state transitions. The compiler supports fully unrolled and time-multiplexed synchronous dataflow, specializing constant arithmetic through distributed arithmetic, sparsity-aware LUT6 packing, and target-aware ternary-adder fusion. Time-multiplexed multiply-accumulate (MAC) implementations further support different throughput requirements. Across five benchmarks, complete-test-set RTL simulation confirms bit-exact agreement with the quantized software models. On MNIST, AudioMNIST, and SHD, DSP-free designs achieve 0.17-2 $\mu$s latency, with arithmetic optimizations reducing LUT utilization by approximately 10-20\% in the spiking multilayer perceptron ablations, and achieve higher throughput per LUT on all configurations. On ADC2021, AQSpike achieves 62.5 ns latency and 84.7\% mean AUC while using over 80\% fewer LUTs and FFs than the prior SNN implementation. On the hls4ml 150P jet classification benchmark, with spiking attention, AQSpike achieves state-of-the-art 82.5\% accuracy, with implementations spanning initiation intervals from 4 to 6144 cycles using distributed arithmetic and serial MACs.

\end{abstract}


\maketitle

\section{Introduction}

Spiking neural networks (SNNs) combine temporal state with sparse, spike-based communication, offering an alternative computational model for efficient and temporally structured inference. FPGAs are particularly well matched to these characteristics because they provide deterministic timing, fine-grained parallelism, customizable arithmetic, and direct integration with streaming interfaces. These properties make the combination attractive for latency-critical applications ranging from real-time scientific instrumentation at the Large Hadron Collider (LHC)~\cite{javed2026fpga, dillon2026anomaly} to sub-microsecond in-sensor filtering~\cite{miniskar2024neuro}.

Efficient SNN inference on FPGAs, however, is not simply a consequence of sparse spike activity. An SNN evolves over multiple algorithmic timesteps, repeatedly evaluating synaptic projections, membrane updates, threshold comparisons, spike generation, and recurrent state transitions.
Spiking attention, such as Spikformer~\cite{spikformer}, further introduces sequence-wise accumulation and buffering for streamed execution.
A hardware implementation must therefore determine not only how spatial computation is mapped onto FPGA resources, but also how computation and state are organized across time. Time-multiplexed architectures reuse arithmetic and neuron logic across timesteps, reducing spatial replication but increasing temporal dependence and control complexity. At the other extreme, spatial and temporal computation can be aggressively unrolled to minimize latency, at substantially higher hardware cost. Prior FPGA accelerators have explored streaming and temporal dataflows to address these challenges~\cite{khodamoradi2021s2n2,liu2022sato,panchapakesan2022syncnn}. As SNN models grow in size and complexity, the interaction among numerical representation, temporal mapping, and hardware cost becomes increasingly important.

Numerical precision is particularly intertwined with SNN dynamics. Unlike feed-forward networks, SNNs maintain persistent neuron states across timesteps. A quantization error in a synaptic contribution or membrane value does not necessarily remain local to one operation: rounding or clipping can alter a threshold crossing, change whether or when a spike is emitted, modify the reset state, and consequently affect later timesteps. At the same time, different quantities, including synaptic weights, membrane states, thresholds, leak parameters, and intermediate currents, can exhibit substantially different precision requirements. Assigning a uniform precision to an entire layer or model can therefore be unnecessarily conservative for some variables while being insufficient for others. This motivates learning heterogeneous precision within the recurrent state transition itself, so that quantization decisions account for their effects on subsequent state evolution and spike timing.

Fine-grained quantization also creates opportunities beyond reducing bitwidth. Once mixed-precision representations are learned, the resulting model exposes structure that can be exploited directly during hardware generation.
Weights assigned zero bitwidth introduce model-level sparsity that can be exploited in locally unrolled kernel implementations,
while the inherent binary nature of spikes further allows constant-weight projections to be expressed as lookup-based partial sums to reduce arithmetic cost. The remaining heterogeneous multi-bit terms can often be realized through narrow constant arithmetic rather than general-purpose multiplication. Thus, the result of quantization is not merely a lower-precision network: it is a structured arithmetic representation containing information about learned precision, sparsity, operand types, and coefficient ranges that can guide FPGA mapping.

Prior research has made substantial progress in SNN quantization, hardware-aware optimization, and FPGA acceleration. Quantization methods optimize synaptic weights and neuron states through integer training, quantization-aware training, or post-training quantization~\cite{yin2024mint, asim2026flowq, lee2026md}. Hardware-aware approaches further combine numerical optimization with implementation considerations, including integer-only inference, pruning, and FPGA resource constraints~\cite{liu2026hardf}. Meanwhile, FPGA frameworks such as SyncNN~\cite{panchapakesan2022syncnn} and Spiker+~\cite{carpegna2024spiker} combine quantization or model optimization with accelerator generation, while hls4ml-SNN~\cite{hls4mlsnn}, ASNPC~\cite{wang2025asnpc}, and YANA~\cite{pachideh2026yana} automate different stages of SNN-to-hardware compilation. PRONTO~\cite{matinizadeh2024open} additionally facilitates SNN hardware verification and benchmarking.

Despite these advances, a key challenge remains in translating \emph{learned fine-grained numerical structure} into \emph{network-specific FPGA implementations}. Existing approaches generally employ fixed or coarsely selected precisions, predefined accelerator datapaths, or hardware mappings that do not systematically exploit heterogeneous precision learned during training. While HGQ~\cite{hgq} and da4ml~\cite{da4ml} establish the benefits of learned heterogeneous precision and specialized arithmetic, da4ml's standalone RTL generation is limited to combinational or stateless II=1 designs

and thus does not directly support SNNs. For stateful SNNs, such specialization must also preserve quantized recurrent-state evolution across timesteps, since numerical deviations can alter spike generation and subsequent computation. Meanwhile, different latency and throughput requirements call for different degrees of spatial replication and arithmetic reuse. This motivates an automatic compilation framework that preserves learned numerical and temporal structure, enabling \emph{bit-exact FPGA arithmetic specialization} and \emph{flexible temporal hardware mapping} within a unified workflow.

We address this gap with \textbf{AQSpike},
an automatic, quantization-aware SNN-to-FPGA compilation framework%
\footnote{\url{https://github.com/calad0i/AutoQSpike}}
that jointly considers fine-grained numerical optimization, bit-exact recurrent SNN lowering, temporal hardware mapping, and FPGA-specific arithmetic realization.

First, at the training level, AQSpike learns heterogeneous fixed point representations for synaptic weights and neuron state variables directly within the recurrent state transition. Building upon High Granularity Quantization (HGQ)~\cite{hgq}, we extend differentiable bitwidth optimization to SNN dynamics while ensuring that the quantized post-reset state is propagated into subsequent timesteps. Training therefore observes the accumulated effects of rounding and clipping on state trajectories and spike timing.

Second, at the hardware level, AQSpike lowers the trained SNN into an exact arithmetic graph that preserves learned fixed point formats, quantized state transitions, and recurrent dependencies. The compiler constructs a network of specialized hardware actors under a deterministic synchronous dataflow model. Small models can be fully unrolled across algorithmic timesteps to form deeply pipelined spatial implementations, while larger networks retain a dedicated actor for each SNN cell or tile, with spatial replication and local arithmetic reuse determined by the target initiation interval. The generated RTL includes arithmetic datapaths, persistent neuron state, timestep sequencing, attention buffers, reset behavior, and control required for complete inference. Both distributed arithmetic (DA)~\cite{da4ml} and time-multiplexed multiply and accumulate (MAC) are supported.

Third, AQSpike propagates the learned numerical structure into FPGA-specific arithmetic optimization. Constant projections can use a distributed-arithmetic backend derived from da4ml~\cite{da4ml}, after which SNN-specific and target-aware transformations exploit operand precision, sparsity, and binary-spike structure. Sparsity-aware LUT6 packing groups eligible binary spike operands into exact lookup-based partial sums, directly matching the 6-input LUT fabric of the target FPGA while retaining multi-bit and unpacked terms in the residual arithmetic graph. A dynamic-programming ternary-adder fusion pass then maps compatible add/subtract chains onto target-specific multi-input carry structures. These transformations preserve numerical behavior exactly, establishing a direct path from \emph{learned numerical structure} to \emph{FPGA-native arithmetic}.

To our knowledge, AQSpike is the first automatic SNN-to-FPGA workflow to propagate differentiably learned fine-grained weight and neuron-state precisions through bit-exact recurrent lowering into network-specific FPGA arithmetic optimization. The main contributions of this work are as follows:

\begin{itemize}
  \item Recurrent-state-aware fine-grained quantization.
        We formulate fine-grained heterogeneous quantization directly within the SNN state transition, jointly optimizing the precision of synaptic and neuron-state variables while propagating quantized state across timesteps.
        Zero-bit assignments simultaneously introduce model-level sparsity, allowing numerical precision and weight sparsity to be learned within one optimization process.

  \item Bit-exact and structure-aware SNN-to-FPGA compilation.
        We develop an automatic compilation framework that preserves learned numerical formats and recurrent-state semantics, supporting fully unrolled and time-multiplexed RTL implementations. The framework manages recurrent state, and attention buffers under synchronous dataflow with optimized kernels enabled by HGQ and distributed arithmetic to support different throughput targeted spiking neural networks. FPGA-specific optimizations further exploit learned numerical structure through distributed arithmetic, LUT6-packed projections, and target-aware ternary-adder fusion.

  \item Comprehensive evaluations.
        We evaluate AQSpike on five benchmarks,  demonstrating low latency and high throughput per LUT at comparable or improved accuracy relative to the listed SNN implementations. The Spike Transformer implementation achieves 82.5\% accuracy on the hls4ml jet classification dataset and demonstrates resource-throughput trade-offs across a wide range of initiation intervals using distributed arithmetic and MAC implementations.

\end{itemize}

\section{Background and Related Work}

\subsection{Spiking Neural Networks}

Spiking neural networks (SNNs) are a biologically inspired alternative to conventional deep neural networks. In this model, neurons communicate through discrete spike events while retaining state across timesteps. This temporal state may provide a compact model of event-driven computation~\cite{gerstner2002spiking,neftci2019surrogate,roy2019spike,eshraghian2023training}.
Typically, SNNs are composed of recurrent layers of spiking neurons, and dense or convolutional projections connect the neurons between layers.

In this study, we use leaky-integrate-and-fire (LIF) neurons with subtractive reset. For stored membrane state $v_t$, input current $I_t$, and pre-reset potential $u_t$, the update order is
\begin{align}
  u_t     & = \beta v_t + I_t,               \\
  s_t     & = \Theta(u_t - V_{\mathrm{th}}), \\
  v_{t+1} & = u_t - s_t V_{\mathrm{th}},
\end{align}
where $\Theta(z)=1$ for $z>0$, $V_{\mathrm{th}}$ is the threshold, and $\beta\in(0,1]$ is the leak factor. In our implementation, we quantize all variables, excluding the already binary spike $s_t$, to fixed-point representations with HGQ, as described in Section~\ref{sec:HGQ}.

Spikformer~\cite{spikformer} extends SNNs with spiking self-attention (SSA), using binary query, key, and value tensors without softmax. In the sequence formulation used here, the attention product can be reassociated as $(QK^T)V=Q(K^TV)$. Computing $K^TV$ first avoids forming the attention score matrix of size sequence length square, giving linear complexity with fixed feature dimension, while the FPGA implementation accumulates contributions across the sequence and buffer queries until the accumulated result is available. These operations complement and are used in combination with the constant weight projections and recurrent neuron updates described above.

\subsection{Related Work}

Quantization has been extensively studied to reduce the computational and storage costs of SNNs. Integer-STBP~\cite{tan2023low} enables low-bitwidth integer-only SNN training and inference. MINT~\cite{yin2024mint} applies quantization-aware training (QAT) to both synaptic weights and membrane potentials, using a shared scale to enable multiplier-less inference. NeuronQuant~\cite{li2025neuronquant} introduces neuron-aware mixed-precision post-training quantization (PTQ), while FlowQ~\cite{asim2026flowq} jointly quantizes weights and membrane potentials using power-of-two-related scales that can be implemented with shifts. More recently, MD-SNN~\cite{lee2026md} combines quantization of weights, membrane potentials, and batch-normalization parameters with membrane-aware knowledge distillation. Dynamic neural thresholding also jointly trains weights and firing thresholds for mixed-signal neuromorphic processors~\cite{han2026dynamic}. While these methods account for SNN numerical behavior and, in some cases, hardware efficiency, they do not generally provide a compilation path that translates learned fine-grained precision and pruning into network-specific, bit-exact FPGA arithmetic.

Several frameworks automate parts of SNN hardware implementation. Early work such as EASpiNN~\cite{panchapakesan2020easpinn} explores automated SNN evaluation on FPGAs. An MLIR-based framework was proposed to generate integrated digital and spiking accelerators~\cite{curzel2021automated}, while Spiker~\cite{carpegna2022spiker} and Spiker+~\cite{carpegna2024spiker} generate customized FPGA architectures, with Spiker+ supporting automatic VHDL generation for trained and quantized SNNs. SyncNN~\cite{panchapakesan2022syncnn} combines fixed-point weight quantization and synchronous SNN execution with parameterized FPGA compute engines. The SNN extension of hls4ml provides an HLS-based deployment path from PyTorch models~\cite{hls4mlsnn}, and ASNPC~\cite{wang2025asnpc} combines hardware templates with compiler passes to generate dataflow-specific SNN circuits. YANA~\cite{pachideh2026yana} further integrates SNN training, optimization, and deployment with an event-driven FPGA accelerator. PRONTO~\cite{matinizadeh2024open} supports hardware prototyping and benchmarking through a PyTorch-connected flow and configurable SystemVerilog testbenches, while NPX~\cite{han2025npx} demonstrates automation from spike-based learning to FPGA neuromorphic-processor prototyping. These frameworks provide different levels of hardware automation, but do not jointly support differentiable fine-grained weight and neuron-state precision learning, bit-exact recurrent-state lowering, and network-specific FPGA arithmetic specialization.

Architecture-specific studies have separately optimized SNN execution on FPGAs and custom accelerators. Prior work jointly explores encoding, neuron models, and FPGA architecture~\cite{fang2020encoding}, while SATO~\cite{liu2022sato} introduces a temporal-oriented dataflow that parallelizes computation across timesteps. S2N2~\cite{khodamoradi2021s2n2} extends a FINN-based architecture to streaming SNN inference with axonal and synaptic delays, while DeepFire~\cite{deepfire} and DeepFire2~\cite{deepfire2} specialize FPGA datapaths for high-throughput convolutional SNN inference. Asynchronously triggered FPGA neurons have also been explored for event-based vision~\cite{wu2023towards}. Hybrid dense and event-driven FPGA execution has been used to exploit the interaction between quantization and spike sparsity~\cite{aliyev2025exploring}, and recent algorithm-hardware co-designs further leverage sparse spike encoding and execution~\cite{liu2026algorithm}. For spiking attention, Spike-driven Transformer introduces an event-driven attention mechanism based on masking and accumulation~\cite{yao2023spike}, while ExSpike~\cite{chen2026exspike} exploits irregular spike sparsity and event compression.
Beyond SNNs, LUTNet~\cite{wang2019lutnet} and LogicNets~\cite{umuroglu2020logicnets} demonstrate that sparse, quantized neural computation can be mapped directly to FPGA lookup tables, but do not address quantized recurrent-state evolution in SNNs.

Prior work covers many parts of the SNN hardware stack, including quantization methods, inference hardware generation and validation for FPGAs, and architecture-specific designs optimizations. However, a systematic path that preserves learned heterogeneous precision with bit-exact lowering is less explored, together with network-specific FPGA arithmetic specialization based on such knowledge. AQSpike fills this gap by combining learned numerical structure and inherent binary-spike characteristics with distributed-arithmetic lowering, LUT6-packed projections, and target-aware ternary-adder fusion, while supporting fully unrolled and time-multiplexed RTL mappings within the same framework.

\begin{figure}[ht]
  \centering
  \includegraphics[width=0.8\columnwidth]{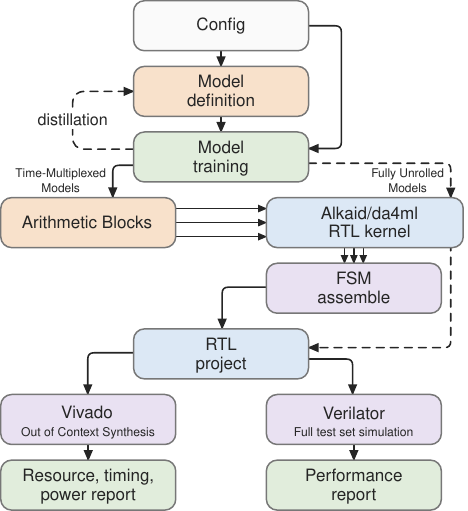}
  \caption{AQSpike workflow from training configuration through automatic quantization and RTL generation to implementation reports and full-test-set simulation.}
  \label{fig:workflow}
  \vspace{-18pt}
\end{figure}

\section{Design and Optimization Methodology} \label{sec:design}

AQSpike preserves and exploits the numerical structure learned during SNN quantization throughout hardware compilation. It first optimizes heterogeneous precision and pruning within the recurrent state transition, then lowers the quantized model into bit-exact arithmetic graphs. These graphs are further optimized by distributed arithmetic, LUT6-packed spike projections, and target-aware ternary-adder fusion.

\subsection{SNN-Aligned Fine-Grained QAT}\label{sec:HGQ}

Numerical precision in an SNN affects its recurrent state trajectory: rounding or clipping can change a firing decision, the ensuing reset, and subsequent spike timing. AQSpike therefore optimizes precision within the spiking state transition used for hardware inference. We use HGQ~\cite{hgq} for differentiable fixed-point quantization and construct IF/LIF layers with separate quantizers for synaptic weights, input currents, leak coefficients, and stored membrane states.

Let $Q_I$, $Q_\beta$, and $Q_v$ denote the learned fixed-point quantizers for input current, leak, and membrane state. The implemented LIF recurrence is $\tilde{u}_t=Q_\beta(\beta)v_t+Q_I(I_t)$, $s_t=\Theta(\tilde{u}_t-V_{\mathrm{th}})$, and $v_{t+1}=Q_v(\tilde{u}_t-s_tV_{\mathrm{th}})$. Synaptic weights are quantized in the preceding projection, and the threshold is quantized on the fly. The post-reset quantized state is fed to the next timestep, such that QAT captures accumulated rounding and clipping and their effect on spike timing. The hard threshold uses an arctangent surrogate only during backpropagation when it is configured to be trainable. The learned precisions may differ across individual weights and state lanes in the same layer.

For prunable parameters, zero bitwidth denotes an identically zero value. This introduces sparsity into the quantized model without requiring a separate pruning mask or training schedule, while sensitive weights and states retain higher precision. The resulting zero-valued coefficients can be eliminated during specialized arithmetic lowering, while their impact on hardware resources depends on the selected implementation strategy, as discussed in Section~\ref{sec:imp_strategy}.

\subsection{Bit-Exact SNN Lowering}

After training, AQSpike lowers each quantized SNN cell into an explicit bit-exact computation graph that preserves the numerical behavior of the trained model. The lowering makes both arithmetic operations and recurrent state transitions explicit, including constant synaptic projections, leak and accumulation, threshold comparison, spike generation, subtractive reset, and state feedback.

Operations are assigned explicit operand widths and binary-point positions.  In particular, the quantized post-reset membrane state is represented explicitly as the state consumed by the next timestep, so the hardware follows the same update order and quantization semantics used during training.

This representation forms the interface between numerical optimization and hardware compilation. Constant projections are subsequently lowered into optimized arithmetic graphs, while spike operands, heterogeneous precisions, and recurrent-state dependencies remain visible to later compiler passes. The temporal realization of these graphs, using either fully unrolled or time-multiplexed architectures, is described in Section~\ref{sec:implementation}.

\subsection{Structure-Aware Projection Lowering}
\label{sec:DA}

CMVM projections in dense, convolutional, and operations account for a large fraction of SNN arithmetic. After training, their coefficients are constant, while their inputs may include binary spikes as well as heterogeneous multi-bit currents and states. AQSpike preserves this operand structure during lowering so that subsequent compiler passes can specialize the resulting hardware accordingly.

For constant matrix-vector multiplication (CMVM) using distributed arithmetic (DA)~\cite{da4ml}, the compiler first aligns the learned fixed-point formats. The remaining constant multiplications are decomposed into signed shifted terms and represented as an add/subtract graph, avoiding general-purpose multipliers without introducing numerical approximation. Graph decomposition and common subexpression elimination use the distributed arithmetic methodology of da4ml~\cite{da4ml}, while AQSpike retains the learned operand widths, binary points, and spike/state types from the bit-exact SNN representation.

The resulting graph provides a common representation for further structure-aware optimization. Terms driven by binary spikes are exposed to the LUT6 packing pass in Section~\ref{sec:lut-packing}, while multi-bit and unpacked terms remain in the residual arithmetic graph. The resulting adder graph is subsequently optimized by the target-aware ternary-adder fusion described in Section~\ref{sec:ternary}.

\subsection{Exploiting Binary Spikes with LUT6-Packed Projections}
\label{sec:lut-packing}

Fine-grained QAT can produce zero-valued weights and one-bit spike operands. For $x_i\in\{0,\Delta_i\}$, each nonzero term in $y_j=\sum_i W_{ji}x_i$ contributes either zero or a known constant. Six such inputs can therefore address a 64-entry table containing their exact partial sum. Each output bit maps to a six-input Boolean function on a LUT6-based FPGA, replacing several shifted terms and their addition tree to reduce the overall LUT count.

\begin{figure}
  \centering
  \includegraphics[width=\columnwidth]{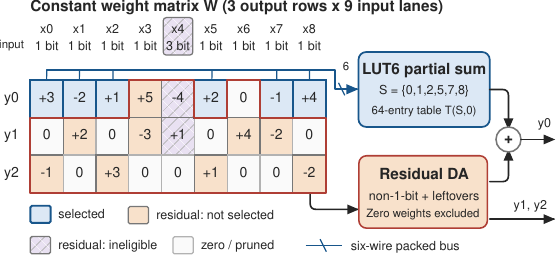}
  \caption{An illustration of the sparsity-aware LUT6 packing algorithm. Eligible weights are ordered by MSB position and occupied bit span before forming complete groups of six. Nonbinary and leftover terms remain in residual distributed arithmetic (DA), while zero terms are ignored.}
  \label{fig:lut_packing}
  \vspace{-10pt}
\end{figure}

Algorithm~\ref{alg:lut_packing} works independently on each output lane. It selects one-bit inputs, and orders eligible weights by MSB position and occupied bit span before forming groups of six. Grouping similar ranges limits the table-output width and hence its physical LUT count. Multibit and leftover terms remain in the residual DA CMVM, as shown in Figure~\ref{fig:lut_packing}. In this way, the zero bit numbers are removed naturally as they are never materialized into packed LUTs or shift-adders in the DA implementation.

The table stores the exact six-term sum for every address. Clearing those weights from the residual matrix prevents duplication, and adding the lookup outputs to the residual reconstructs the original CMVM exactly.

\begin{algorithm}
  \caption{LUT6 packing for binary-input CMVM}
  \label{alg:lut_packing}
  \KwIn{constant matrix $W$, input variables $x_i$, group size $g=6$}
  \KwOut{lookup partial sums plus residual matrix}
  \ForEach{output lane $j$}{
    $E_j \leftarrow \{i \mid W_{ji}\neq0 \land \mathrm{bitwidth}(x_i)=1\}$\;
    sort $E_j$ by $(\mathrm{MSB}(|W_{ji}|),\mathrm{width}(|W_{ji}|))$\;
    \While{$|E_j|\ge g$}{
      $S \leftarrow$ pop the first $g$ indices from $E_j$\;
      $a \leftarrow \sum_{k=0}^{g-1}(x_{S_k}/\Delta_{S_k})2^k$\;
      build $T_{S,j}[a]=\sum_{k=0}^{g-1}W_{jS_k}x_{S_k}$ for all $a\in[0,2^g-1]$\;
      emit lookup $T_{S,j}[a]$\;
      set $W_{jS_k}\leftarrow0$ for all $S_k\in S$\;
    }
  }
  lower residual $W$ with DA and add all lookup outputs\;
\end{algorithm}

\subsection{Target-Aware Ternary-Adder Fusion}
\label{sec:ternary}

After DA lowering and LUT6 packing, the adder DAG contains binary add/subtract nodes. Directly mapping $(a\mathbin{\pm}b)\mathbin{\pm}c$ materializes an intermediate sum and another LUT/carry level. LUT6 logic can
form the bitwise select/generate functions of a three-operand sum, while CARRY4 on 7-series devices or CARRY8 on UltraScale+ propagates the carry~\cite{ternary}.
For an edge $u\!\rightarrow\!v$ in this DAG, $u$ produces an operand consumed by $v$; we call $v$ the parent and $u$ its child. We fuse legal parent-child pairs before target-specific RTL emission.

A pair $(v,u)$ is eligible when both nodes are add/subtract operations and the child $u$ has exactly one consumer, allowing the intermediate to be removed without duplicating logic. Because fusions cannot overlap, Algorithm~\ref{alg:ternary-fusion} uses dynamic programming to choose among conflicting edges. A candidate $(v,u)$ has score
\begin{equation}
  \operatorname{score}(v,u)
  =\left(1,\,w_u,\,w_{\max,u},\,w_{\Sigma,u},\,-\operatorname{id}(u)\right),
  \label{eq:fusion-score}
\end{equation}
where $w_u$ is the child output width and $w_{\max,u}$ and $w_{\Sigma,u}$ are the maximum and sum of its input widths. Lexicographic comparison first maximizes fusion count, then favors wider intermediates, with the final term providing deterministic tie-breaking.

The unique-consumer condition gives each candidate child at most one candidate parent, so the candidate edges form a forest. $\operatorname{free}[v]$ records the best subtree score when $v$ is not fused into its parent and may fuse with one child. $\operatorname{blocked}[v]$ records the score when $v$ is already fused into its parent and cannot fuse with a child. Root recovery yields a maximum-cardinality, non-overlapping fusion set in linear time. RTL emission retains the node widths and binary-point alignment and maps each ternary node to the target carry primitive, preserving bit-exactness on both evaluated architectures.

\begin{algorithm}[ht]
  \caption{DP selection of ternary-adder fusions}
  \label{alg:ternary-fusion}
  \KwIn{DAG of binary add/subtract nodes}
  \KwOut{non-overlapping parent-child fusion edges}
  \ForEach{node $v$ in topological order}{
    $C(v)\leftarrow\{u\in\mathrm{inputs}(v)\mid u\text{ is add/sub}\land\mathrm{refcnt}(u)=1\}$\;
    $B\leftarrow\sum_{u\in C(v)}\mathrm{free}[u]$\;
    $\mathrm{blocked}[v]\leftarrow B$; $\mathrm{free}[v]\leftarrow B$\;
    \ForEach{$u\in C(v)$}{
      $s\leftarrow B-\mathrm{free}[u]+\mathrm{score}(v,u)+\mathrm{blocked}[u]$\;
      \If{$s>\mathrm{free}[v]$}{
        choose edge $(v,u)$; $\mathrm{free}[v]\leftarrow s$\;
      }
    }
  }
  Recover chosen non-overlapping edges from roots\;
  Rewrite each selected pair as one ternary sum\;

\end{algorithm}

\section{Implementation}
\label{sec:implementation}
The optimized arithmetic graphs from Section~\ref{sec:design} are assembled into complete SNN hardware under a deterministic synchronous dataflow model. Its two temporal mappings provide fully unrolled pipelines for small models with tight latency constraints and dedicated cell actors with local state reuse for larger models. This section describes their temporal organization, feedback pipelining, and automatic RTL generation.

\subsection{Automatic SNN-to-RTL Generation}
\label{sec:snn-rtl}

The Alkaid static-kernel backend~\cite{alkaid} generates combinational or stateless pipelined kernels. We extend it with an SNN front end and a system-level RTL assembler that generates the persistent state, timestep schedule, and control required by an SNN. The front end expands each trained cell into a bit-exact graph of constant projections, leak and accumulation, threshold and spike generation, subtractive reset, and explicit state edges. The fully unrolled mapping replicates the graph across all algorithmic timesteps. State values become internal edges between successive copies, and pipeline registers form a stateless spatial pipeline that can accept one new sample per cycle. We use it for the small, latency-critical LHC model.

The time-multiplexed mapping uses stateful hardware actors that reuse computation across timesteps, with spatial replication determined by the target initiation interval. Each actor maintains the recurrent state and follows an automatically generated timestep schedule.
The kernels form a synchronous static-dataflow graph, and an automatically generated finite-state machine sequences its timesteps, updates and resets state, and marks the final output.

\begin{figure*}[htp]
  \centering
  \includegraphics[width=0.9\textwidth]{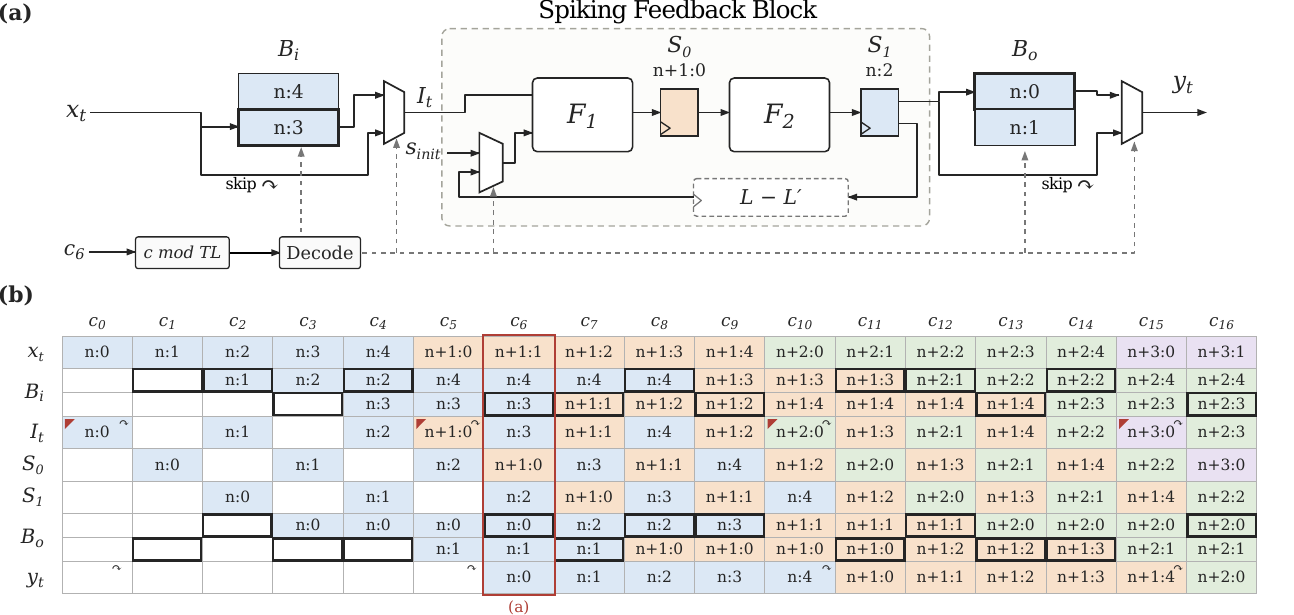}
  \vspace{-8pt}
  \caption{
    Example pipeline of the feedback loop in our time-multiplexed SNN implementation. (a) One block of the time-multiplexed SNN implementation. (b) The pipeline timing diagram of the registers and wires in a feedback loop with $L=L'=2$ and sequence length $T=5$. $x_t, y_t$: input/output token at $t$. $I_t$: input to the recurrent feedback block at $t$. The others are the corresponding registers shown in the figure. $B_{i/o}$ are input/output buffers, $F_*$ and $S_*$ are feed-forward stages' combinational blocks and their registers, $s_\mathrm{init}$ is initial membrane state, $c_*$ is clock cycle (shown at $c_6$) and $[n:t]$ denotes frame number n, timestep t, colors denote frames.
  }
  \label{fig:token}
  \vspace{-4pt}
\end{figure*}

The dense projections are CMVMs implemented using pipelined distributed arithmetic or time-multiplexed MAC kernels. However, to reach higher operating frequencies, the feedback loop of the recurrent SNN cell also needs to be pipelined. Figure~\ref{fig:token} shows an example of a feedback loop with $L=L'=2$ and sequence length $T=5$. $L'$ is the minimum number of pipeline stages required for each individual recurrent SNN cell, which is determined by the longest combinational path. $L$ is the number of samples coexisting in one feedback pipeline. We choose the smallest integer $L\ge L'$ satisfying $T\cdot \mathrm{gcd}(L, II)\le II$ to avoid conflicting reads or writes at the input and output ports. For the MNIST at lower accuracy tier, AudioMNIST, and SHD models, $L$ values of 2, 3, and 1 are used, respectively, for running at 160 MHz on the Zynq-7000 device. For the convolutional MNIST model for higher accuracy, $L=3$ is used to meet the timing requirement of 200 MHz. The LHC model is fully unrolled and pipelined, so no registered feedback loop is needed. Since larger $L$ leads to higher end-to-end latency, for Spikformer, we choose an II of 65 instead of 64 to have $L=2$ and avoid extending it to $3$ due to the coprime requirement.

The flow then emits the kernels, state/control logic, interfaces, and synthesis project as one RTL design. Verilator simulation checks its outputs against the quantized model, and all later transformations are bit-exact.

\subsection{Locally Parallel and Time-Multiplexed Implementations}
\label{sec:imp_strategy}

While this work focuses on kernel-level unrolled implementations leveraging distributed arithmetic, our framework also supports conventional multiply and accumulate (MAC) operations for CMVMs. For the jet tagging model, we implement both the locally parallel and time-multiplexed models to demonstrate the tradeoffs. The MNIST convolutional encoder uses both backends across its two layers. Given the sequence length $T$ and target initiation interval $II$, each linear projection kernel for the LIF cells has $\lfloor II/T\rfloor$ cycles per input token to finish the computation if $II\ge T$, or $\lceil T/II\rceil$ II=1 kernels are needed to finish the computation if $II<T$. While the distributed arithmetic implementation~\cite{da4ml} has a higher efficiency in terms of throughput per resource, it cannot benefit from relaxed throughput requirements when absolute area is the constraint.

The hardware impact of zero-bit assignments also depends on the arithmetic backend. In DA implementations, zero-valued coefficients can be eliminated from the constant arithmetic graph, reducing logic even when the hardware is reused across timesteps. In contrast, time-multiplexed MAC implementations share processing elements across multiple weights. Zero-bit assignments therefore do not inherently reduce the number of processing elements or execution cycles.

\begin{figure*}
  \centering
  \includegraphics[width=0.75\textwidth]{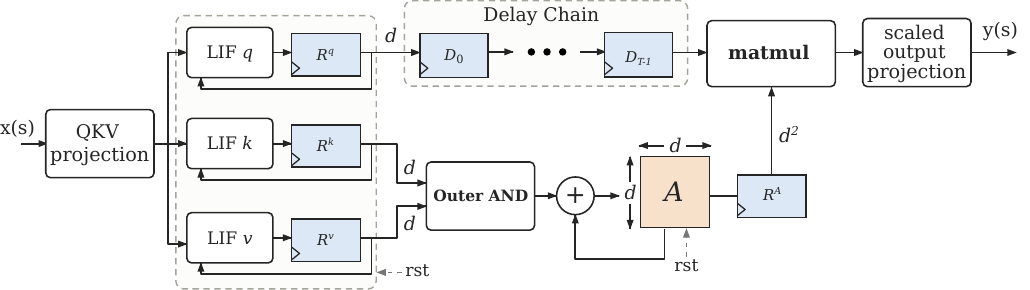}

  \caption{
    The implementation of an SSA module when the initiation interval equals the input sequence length ($II=T$).
  }
  \label{fig:spikformerattn}

\end{figure*}

\subsection{Spikformer Attention}

We implement the Spikformer attention module~\cite{spikformer} in a fully pipelined manner. In standard attention, we have
\begin{equation}
  \mathrm{Attention}(Q,K,V) = \mathrm{Softmax}\left(\frac{QK^T}{\sqrt{d_k}}\right)V,
\end{equation}
where $Q$, $K$, and $V$ are the query, key, and value matrices, respectively, and $d_k$ is the dimension of the key. Since $Q,K\in R^{T\times d_k}$, the $QK^T$ operation is quadratic in the sequence length $T$. When all of $Q$, $K$, and $V$ are spike sequences, following~\cite{spikformer}, we skip the softmax operation, and the attention operation becomes
\begin{equation}
  \mathrm{SpikformerAttention}(Q,K,V) = \frac{(QK^T)V}{\sqrt{d_k}}=\frac{Q(K^TV)}{\sqrt{d_k}},
\end{equation}
which has linear complexity in $T$ for fixed feature dimensions by computing $K^TV$ first. We illustrate our implementation of a spiking self attention (SSA) module in Figure~\ref{fig:spikformerattn} for the $II=T$ case. For simplicity, we choose $d_v=d_k=d$ in our implementation. Since $Q, K, V$ are all generated in sequence, one or more timesteps per clock cycle, we compute $K^TV$ with an outer-AND with a registered accumulator $A$ of size $d^2$ elements. The $Q$ stream is delayed by $T$ cycles to align with the $K^TV$ result, and $Q(K^TV)$ is obtained with matrix multiplication realized as AND-accumulate operations. To reduce overhead, the $\sqrt{d}$ scale divisor is rounded to the nearest power of two and fused into the output dense projection operation. When $II\neq T$, the accumulator $A$ size and the delay chain length are adjusted accordingly. The register $R^A$ may be removed when $II>T$.

\section{Evaluation and Analysis}\label{sec:eval}

\begin{table*}
  \centering
  \caption{Same-task FPGA SNN comparison. MNIST entries are grouped by classification accuracy.}

  \label{t:eval}

  \setlength{\tabcolsep}{4pt}
  \newcommand{\trow}[1]{\multirow{2}{*}{#1}}
  \renewcommand{\arraystretch}{1.08}
  \begin{adjustbox}{max width=\textwidth,center}
    \begin{threeparttable}
      \begin{tabular}{@{}llccccccccrrrrrr@{}}
        \toprule
        \trow{Task} & \trow{Design}                                & \trow{W [bit]} & \trow{M [bit]} & Accuracy       & \trow{$T$} & Throughput               & \trow{FPGA} & Freq. & Latency       & \trow{LUT}                         & \trow{FF}     & \trow{BRAM}  & \trow{DSP} & Dyn. & FPS/LUT                   \\
                    &                                              &                &                & [$\%$]         &            & [kFPS]                   &             & [MHz] & [$\mu$s]      &                                    &               &              &            & [mW] &                           \\
        \midrule
        \multirow{11}{*}{MNIST (high)}
                    & E3NE [TPDS'22]~\cite{e3ne}                   & 4              & N.R.           & 99.3           & 4          & 2.45                     & VU13P       & 200   & 409           & 41k                                & 36k           & N.R.         & 0          & N.R. & 0.0598                    \\
                    & [ICCAD'20]~\cite{fang2020encoding}           & 16             & N.R.           & 99.2           & N.R.       & 2.12                     & XCZU9EG     & 125   & 520           & 156.0k                             & 233.5k        & 282          & 1794       & N.R. & 0.0136                    \\

                    & [NC'20]~\cite{ju2020fpga}                    & 8              & N.R.           & 98.9           & 10         & 0.164                    & ZCU102      & 150   & 6110          & 107.3k                             & 67.3k         & 264.5        & N.R.       & N.R. & 0.00153                   \\
                    & SyncNN [FPL'21]~\cite{syncnn}                & 4              & N.R.           & 99.3           & N.R.       & 13.1                     & ZCU102      & 200   & $76.4$        & $\sim213.8$k                       & N.R.          & N.R.         & $\sim680$  & N.R. & $\sim0.0613$              \\
                    & DeepFire [FPL'21]~\cite{deepfire}            & 8              & N.R.           & 99.1           & N.R.       & 40.1                     & ZCU102      & 500   & N.R.          & 55k                                & N.R.          & 138.5        & 271        & N.R. & 0.729                     \\
                    & DeepFire2 [TC'23]~\cite{deepfire2}           & 8              & N.R.           & 99.2           & 1          & 79                       & VCU118      & 600   & N.R.          & 8.8k                               & N.R.          & 30\tnote{c}  & 132        & N.R. & 8.98                      \\
                    & SFATTI [ICIPW'25]~\cite{sfatti}              & 6              & 9              & 97.5           & 10         & 18.9                     & XC7K160T    & 163.9 & 53.0          & 4.0k                               & 2.8k          & 13.5         & 0          & 231  & 4.72                      \\
                    & LIF-only [Arxiv'25]~\cite{lifonly}           & N.R.           & N.R.           & 99.0           & N.R.       & $\sim3.4$                & ZCU102      & 300   & $\sim290$     & 56.5k                              & N.R.          & N.R.         & 0          & N.R. & $\sim0.0602$              \\
                    & [ISCAS'26]~\cite{song2026layeraware}         & 4              & 13             & 98.3           & 20         & 78.5                     & XC7A35T     & 100   & 12.74         & $\sim6.7$k                         & N.R.          & N.R.         & N.R.       & 476  & $\sim11.7$                \\
                    & PSNN [Arxiv'26]~\cite{psnn}                  & 8              & 32             & 96.7           & 16         & $12.2$                   & XC7A200T    & 167   & 82            & 16.0k                              & 8018          & 0            & 0          & 197  & 0.762                     \\
                    & \textbf{AQSpike (SCNN)}                      & $2.6\pm0.7$    & $3.7\pm0.5$    & 99.0           & 8          & $\mathbf{1.4\times10^3}$ & XC7Z020     & 200   & \textbf{2.02} & 18.3k                              & 21.5k         & \textbf{0}   & \textbf{0} & 773  & \textbf{75.7}             \\

        \midrule
        \multirow{5}{*}{MNIST (low)}
                    & Spiker [ISVLSI'22]~\cite{carpegna2022spiker} & 5              & 16             & 73.96          & 3500       & $4.65$                   & Artix-7     & 100   & 215           & 29145                              & 26853         & 45           & N.R.       & N.R. & 0.16                      \\
                    & Spiker+ [TETC'24]~\cite{carpegna2024spiker}  & 4              & 6              & 93.85          & 100        & $1.28$                   & XC7Z020     & 100   & 780           & \textbf{4314}                      & 3298          & 18           & 0          & N.R. & 0.297                     \\
                    & ModNEF [TACO'25]~\cite{modnef}               & 10             & N.R.           & 95.76          & 100        & $8.70$                   & XC7Z020     & 125   & 115           & 5947                               & \textbf{3060} & 42.5         & 0          & N.R. & 1.46                      \\
                    & VQ4SNN [Arxiv'26]~\cite{vq4snn}              & 5              & 11             & 95.29          & 25         & $4.07$                   & Artix-7     & 100   & 246           & 7055                               & 3606          & 8.5          & N.R.       & N.R. & 0.577                     \\
                    & \textbf{AQSpike (SMLP)}                      & $4.0\pm1.1$    & $7.8\pm1.3$    & \textbf{96.04} & 25         & $\mathbf{6.4\times10^3}$ & XC7Z020     & 160   & \textbf{0.38} & 4991                               & 4640          & \textbf{0}   & \textbf{0} & 325  & $\mathbf{1.28\times10^3}$ \\
        \midrule
        \multirow{4}{*}{SHD}
                    & Spiker+ [TETC'24]~\cite{carpegna2024spiker}  & 6,5\tnote{a}   & 8              & 72.99          & 100        & $1.85$                   & XA7Z020     & 100   & 540           & \multicolumn{2}{c}{18268\tnote{b}} & 51            & N.R.         & N.R.       & N.R.                             \\
                    & VQ4SNN [Arxiv'26]~\cite{vq4snn}              & 7              & 14             & 72.00          & 100        & $0.415$                  & Artix-7     & 100   & 2412          & 13628                              & \textbf{5686} & 19.5         & N.R.       & N.R. & 0.0305                    \\
                    & hls4ml [Arxiv'26]~\cite{hls4mlsnn}           & 10             & 10             & 73.95          & 140        & 37.2                     & XCZU7EV     & 62.5  & 33.6          & 109548                             & 14276         & 6            & 0          & N.R. & 0.34                      \\
                    & \textbf{AQSpike (SMLP)}                      & $6.0\pm1.0$    & 6              & \textbf{78.93} & 16         & $\mathbf{1.0\times10^4}$ & XC7Z020     & 160   & \textbf{0.17} & \textbf{10182}                     & 6964          & \textbf{0}   & \textbf{0} & 794  & \textbf{982}              \\
        \midrule
        \multirow{3}{*}{AudioMNIST}
                    & Spiker+ [TETC'24]~\cite{carpegna2024spiker}  & 5              & 8              & 89.82          & 73         & $12.5$                   & XA7Z020     & 100   & 80            & \multicolumn{2}{c}{10124\tnote{b}} & 16            & N.R.         & N.R.       & N.R.                             \\
                    & VQ4SNN [Arxiv'26]~\cite{vq4snn}              & 6              & 12             & 90.60          & 100        & $1.58$                   & Artix-7     & 100   & 632           & 7562                               & \textbf{3375} & \textbf{7.5} & N.R.       & N.R. & 0.209                     \\
                    & \textbf{AQSpike (SMLP)}                      & $4.0\pm1.5$    & $8.7\pm2.1$    & \textbf{91.67} & 100        & $\mathbf{1.6\times10^3}$ & XC7Z020     & 160   & \textbf{1.99} & \textbf{6070}                      & 4963          & 10           & \textbf{0} & 994  & \textbf{264}              \\
        \bottomrule
      \end{tabular}
      \begin{tablenotes}[flushleft]\small
        \item N.R.: not reported in the available source. k denotes $10^3$. Dyn. includes only explicitly reported dynamic power. FPS/LUT denotes throughput normalized by LUT count.
        \item $T$ is the number of algorithmic input timesteps. W and M are the weights and membrane, respectively.
        \item[a] Spiker+ uses 6-bit feed-forward and 5-bit recurrent weights on SHD.
        \item[b] The source reports only the combined LUT+FF ``logic-cell'' total.
        \item[c] 4 URAM blocks are used in addition.
      \end{tablenotes}
    \end{threeparttable}
  \end{adjustbox}

\end{table*}

\begin{table*}
  \centering
  \caption{FPGA comparison for LHC ADC2021 anomaly detection.}

  \label{tab:lhc_anomaly}
  \setlength{\tabcolsep}{3.0pt}

  \begin{adjustbox}{width=0.8\textwidth,center=\textwidth}
    \begin{threeparttable}
      \begin{tabular}{lccccc|rrrrrr}
        \toprule
        Implementation                  & \multicolumn{5}{c|}{AUC $\uparrow$} & \multicolumn{6}{c}{FPGA implementation}                                                                                                              \\
        \cmidrule(lr){2-6}\cmidrule(l){7-12}
                                        & $A_{4\ell}$                         & $h^+$                                   & $h^0$  & $\phi$ & Avg.   & Lat. [ns]          & LUT   & DSP & FF    & $F_{\mathrm{max}}$ [MHz] & Dyn. [mW] \\
        \midrule
        SNN-AE~\cite{javed2026fpga}     & 88.0\%                              & 89.9\%                                  & 71.9\% & 80.2\% & 82.5\% & $\sim720$\tnote{a} & 23.5k & 8   & 45.9k & $\geq200$                & N.R.      \\
        fAD (DNN)~\cite{vaselli2025fad} & 86.0\%                              & 82.0\%                                  & 66.2\% & 76.6\% & 77.7\% & 35                 & 5,978 & 28  & 1,683 & $\geq200$                & N.R.      \\
        \textbf{AQSpike (SMLP)}         & 88.9\%                              & 89.0\%                                  & 74.3\% & 86.8\% & 84.7\% & 62.5               & 3,826 & 0   & 1,885 & 207.9                    & 215       \\
        \bottomrule
      \end{tabular}
      \begin{tablenotes}[flushleft]\small
        \item N.R.: not reported. AUC values are percentages.
        \item[a] Estimated from SNN-AE designs with different timestep counts as the source does not otherwise report it.
      \end{tablenotes}
    \end{threeparttable}
  \end{adjustbox}

\end{table*}

\subsection{Evaluation Protocol}

We target a Virtex UltraScale+ \texttt{xcvu9p-flga2104-2L-e} device for LHC anomaly detection and a Zynq-7000 \texttt{xc7z020clg484-3} device for the three classification tasks. For the Spikformer jet tagging task, we target a Virtex UltraScale+ \texttt{xcvu13p-flga2577-2-e} device, aligned to the prior works on the same dataset. The designs are synthesized, placed, and routed with Xilinx Vivado~2025.1. Tables~\ref{t:eval} and~\ref{tab:lhc_anomaly} report post-route resources and timing. The reported latencies and throughputs use the achieved clock in Table~\ref{t:eval} and timing-derived $F_{\mathrm{max}}$ in Tables~\ref{tab:lhc_anomaly}, ~\ref{tab:jet150}, and ~\ref{tab:ablation_zynq}. For every task, Verilator simulates the complete held-out test set and confirms bit-exact agreement between the generated RTL and the quantized software model. All task-level metrics for our designs are computed directly from RTL outputs.

MNIST, AudioMNIST, and SHD use a time-multiplexed datapath that retains neuron state and is reused across model timesteps. The convolutional MNIST model time-multiplexes the execution of individual convolution kernels, one at a clock. SHD pipelines its static input projection before reusing the LIF/readout cell. The smaller LHC model is fully unrolled and pipelined together with its anomaly-score calculation.

\subsection{Classification Tasks and Results}

For MNIST, we use two architectures targeting different accuracy-resource-throughput tradeoffs. The higher accuracy spiking convolutional neural network (SCNN) has two convolutional encoder followed by a dense classification head. The SCNN uses directly binarized inputs held for $T=8$ clock cycles and a convolutional encoder of two layers with $2\times 2$ max pooling in between and a downstream dense classification head. The smaller model uses Bernoulli rate-encoded inputs with a masked $784\!\rightarrow\!196\!\rightarrow\!40\!\rightarrow\!10$ spiking multilayer perceptron (SMLP) classifier with a $2\times2$ OR-pooling layer, a spiking hidden layer, and a non-firing LIF readout over 25 timesteps. AudioMNIST uses thresholded mel-spectrogram spikes and a $40\!\rightarrow\!48\!\rightarrow\!24\!\rightarrow\!10$ SMLP classifier with two spiking hidden layers and a temporal current-sum readout over 100 timesteps. For SHD, off-chip temporal and channel-wise average pooling reduces the raw binned $100\times700$ time-channel input to $20\times10$, which is flattened and repeated over 16 model timesteps. We use an SMLP classifier of $200\!\rightarrow\!12\!\rightarrow\!48\!\rightarrow\!20$, where two dense projections are used before one LIF layer and a temporal sum readout. We report network latency and resources from Vivado post-route reports, and all accuracies are measured from complete-test-set RTL outputs.

The MNIST SCNN uses a pipeline with an initiation interval of 144 clock cycles, with distributed arithmetic for the first convolutional layer's kernel. Time-multiplexed MAC is used for the second convolution's kernel, since its invocation count is 1/4 of the previous convolution's due to the pooling and II=4 execution is possible. Line buffer is used in between the two convolution layers. The MNIST SMLP, AudioMNIST, and SHD implementations use an initiation interval of $T$ clock cycles and distributed-arithmetic CMVM kernels. All four designs use no DSPs, and only AudioMNIST requires BRAM.

Table~\ref{t:eval} shows that the MNIST SCNN achieves $99.0\%$ accuracy, only $0.3$ percentage points below the best listed MNIST accuracy. The SMLP designs improve the best prior accuracy in their respective comparison groups by $0.3$, $5.0$, and $1.1$ percentage points for MNIST, SHD, and AudioMNIST, respectively. Across the four designs, mean weight precisions range from $2.6$ to $6.0$ bits and membrane-state precisions from $3.7$ to $8.7$ bits. Each design achieves the highest reported throughput per LUT within its group, while using no DSPs and only one design using moderate amount of BRAM.

All four designs complete inference in $2~\mu$s. Relative to the lowest available prior latency in each comparison group, the MNIST SCNN reduces latency by about $84\%$, while the three SMLP designs reduce latency by $97.5$-$99.7\%$. The three SMLP designs also reduce LUT usage by approximately $20$-$30\%$ relative to VQ4SNN.

The prior works use different FPGA parts, tool versions, network architectures, and input encodings. We followed VQ4SNN~\cite{vq4snn}'s preprocessing for the MNIST SMLP and AudioMNIST, whereas the MNIST SCNN uses directly binarized inputs and SHD uses a smaller pooled input.

\subsection{LHC Anomaly Detection}

The ADC2021 experiment uses the transverse momentum of each object slot, normalized with background statistics. Fixed background partitions are used for training, model selection, and final testing, while each signal is independently divided between model selection and evaluation. A symmetric SNN autoencoder is trained on background reconstruction error and evaluated with signal-versus-background ROC AUC. Verilator processes the complete held-out background and signal partitions.

As shown in Table~\ref{tab:lhc_anomaly}, the proposed design improves mean AUC over SNN-AE by about two percentage points while reducing latency and logic utilization by over 80\% and eliminating DSP usage. The largest AUC gain is around $7\%$ for the $\phi$ signal.

Compared with the non-spiking fAD implementation~\cite{vaselli2025fad}, our design improves mean AUC by around $7\%$ and uses around 40\% fewer LUTs without any DSPs, but at higher latency. Both designs satisfy the $100$~ns latency requirement of typical LHC trigger applications~\cite{cms-tdr-021,atlas-tdr-029,axol1tl,tgc}. Hence, while fAD remains the faster implementation, the proposed SNN provides a stronger accuracy-resource trade-off within the trigger latency requirement.

\subsection{Spikformer for Jet Classification}
\begin{figure*}
  \centering
  \includegraphics[width=0.99\textwidth]{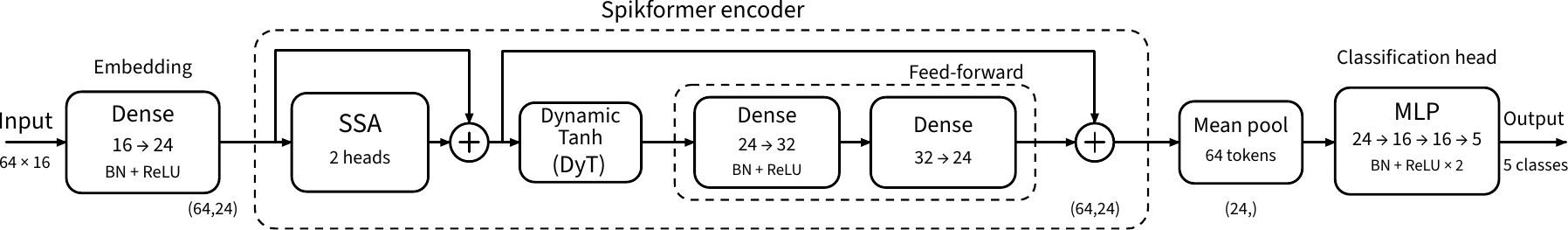}

  \caption{
    Architecture of the Spikformer model used for the hls4ml jet classification task.
  }
  \label{fig:spikformer}

\end{figure*}

\begin{table*}[htb]

  \centering

  \newcommand{\acc}{Accuracy (\%)}
  \newcommand{\lat}{Latency (ns)}
  \newcommand{\lut}{LUT (k)}
  \newcommand{\ff}{FF (k)}

  \caption{Comparison of our AQSpike with existing GNN, MLP-Mixer, and Transformer-based accelerators on the hls4ml jet tagging dataset. The AQSpike rows correspond to different target initiation intervals. The $II\le65$ designs use DA kernels, the $II=512$ design mixes DA and MAC kernels, and the $II\ge1024$ designs use MAC kernels. 65 is used instead of 64 to avoid the enlargement of $L$ that leads to higher latency at the cost of one idle cycle. The AQSpike results are obtained targeting the Xilinx UltraScale+ VU13P FPGA (\texttt{xcvu13p-flga2577-2-e}) with out-of-context synthesis.}

  \label{tab:spikformer}

  \begin{adjustbox}{max width=0.8\textwidth,center}

    {\begin{tabular}{c|ccccccccc}
        \toprule
        Model                                   & \acc & \lat  & DSP    & \lut & \ff & BRAM36 & II (clk) & \fmax \\
        \hline
        GNN (AICAS'22)~\cite{que2022reconf}     & 78.7 & 3000  & 7417   & 810  & 205 & 924    & 600      & N/A   \\
        Linformer (ML4PS'25)~\cite{smallxfm}    & 79.8 & 78    & 0      & 202  & N/A & 0      & 1        & N/A   \\
        GNN (FPL'22)~\cite{que2022opt}          & 80.4 & 10660 & 12,284 & 1515 & 533 & 1607   & 650      & N/A   \\
        GNN U4 (TECS'24)~\cite{que2024ll}       & 80.9 & 650   & 8,945  & 855  & 201 & 25     & 100      & N/A   \\
        GNN U5 (TECS'24)~\cite{que2024ll}       & 81.2 & 905   & 8,986  & 815  & 189 & 37     & 150      & N/A   \\
        MLPM (MLST'25)~\cite{sun2025fast}       & 81.6 & 65    & 0      & 126  & 32  & 0      & 1        & 213.9 \\
        JEDI-linear (FPT'25)~\cite{jedi-linear} & 82.4 & 93    & 0      & 192  & 92  & 0      & 1        & 268.1 \\

        \textbf{AQSpike (Spikformer)}           & 82.5 & 908   & 0      & 1097 & 896 & 128    & 4        & 179.5 \\
        \textbf{AQSpike (Spikformer)}           & 82.5 & 965   & 0      & 549  & 456 & 152    & 8        & 175.1 \\
        \textbf{AQSpike (Spikformer)}           & 82.5 & 1088  & 0      & 76   & 65  & 8      & 65       & 211.4 \\
        \textbf{AQSpike (Spikformer)}           & 82.5 & 5487  & 39     & 63   & 52  & 8      & 512      & 205.6 \\
        \textbf{AQSpike (Spikformer)}           & 82.5 & 10278 & 220    & 27   & 25  & 8      & 1024     & 206.9 \\

        \textbf{AQSpike (Spikformer)}           & 82.5 & 40300 & 63     & 24   & 22  & 10     & 6144     & 209.8 \\
        \midrule
      \end{tabular}}
  \end{adjustbox}

  \label{tab:jet150}
\end{table*}

\begin{figure}
  \centering
  \includegraphics[width=0.99\columnwidth]{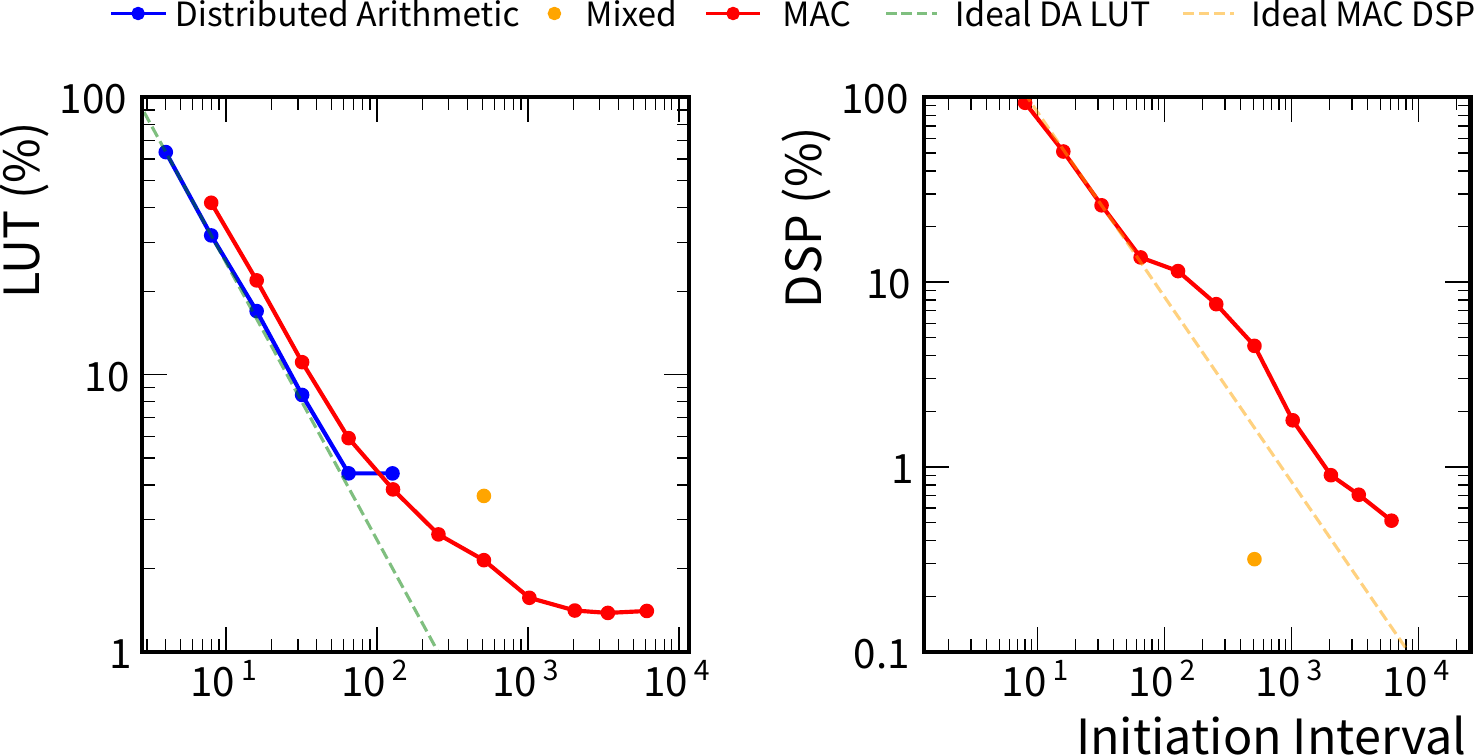}
  \vspace{-8pt}
  \caption{
    LUT and DSP usage as percentage of the capacity of the Xilinx XCVU13P device versus initiation interval (II) for the Spikformer implementation. XCVU13P has 1,728,000 LUTs and 12,288 DSPs. All implementations are bit-exact and achieve the same accuracy of 82.5\% on the hls4ml jet classification dataset. The mixed design point only has some kernel implemented with MAC, thus could go under the pure MAC ideal line.
  }
  \label{fig:tradeoff}

\end{figure}

We implement and evaluate the Spikformer attention model on the hls4ml jet classification benchmark~\cite{hls4ml-dataset,dataset2}, a common benchmark dataset targeting real-time event processing adopted by the high energy physics community~\cite{que2022opt,  que2024ll, odagiu2024ultrafast, sun2025fast}. The dataset includes five classes of jets defined by their originating particles: gluons (g), light quarks (q), W bosons (W), Z bosons (Z), and top quarks (t). This dataset has 620,000 jets in the training set and 260,000 jets in the test set, both balanced between the different classes.

The Spikformer model used for this task, shown in Figure~\ref{fig:spikformer}, has one Spikformer encoding layer with 2 attention heads, each of 16 dimensions, followed by a dense classification head. Instead of layer normalization, we adopted Dynamic Tanh (DyT) for normalization~\cite{dyt}, which combines learned scaling with an affined hyperbolic tangent activation. The input is a jet represented as a sequence of particles of length 64 with 16 features per particle, and the output are logits for the five classes. When there are fewer than 64 particles in a jet, the features corresponding to the missing particles are padded with zeros. Importantly, since we want to demonstrate the tradeoff between the distributed arithmetic implementation and the conventional MAC-based implementation suitable for high and low throughput requirements, respectively, the Spikformer model is trained with tensor-wise heterogeneous quantization to allow the time-multiplexed implementation to reuse processing elements.

We show six implementations of the same trained model with different throughput requirements in Table~\ref{tab:jet150}, along with prior state-of-the-art implementations on the same dataset. The proposed design achieves the state-of-the-art accuracy of 82.5\%, with different working points trading off latency and resource usage. However, due to the nature of sequential processing, the latency remains higher than the fully unrolled family of models, such as JEDI-linear~\cite{jedi-linear} or MLP-Mixers~\cite{sun2025fast}.

In Figure~\ref{fig:tradeoff}, we show the tradeoff between throughput and LUT and DSP usage for the proposed Spikformer implementation, covering initiation intervals from 4 to 6144. The dashed lines show the ideal LUT and DSP scaling relationship with II ($\propto 1/II$). The distributed arithmetic implementation uses no DSPs, and the mixed design implements only some kernels with MAC and uses a small number of DSPs. When the required II is smaller than 64, the distributed arithmetic implementation uses fewer LUTs and DSPs, since locally fully pipelined computing kernels can be fully utilized. In this regime, scaling of both strategies is close to ideal as the behavior is dominated by (de)duplicating the computing kernels. When the required II is larger than 64, the distributed arithmetic implementation stops scaling, while MAC reuse continues to reduce LUT usage but still consumes DSPs. If using the sum of LUT and DSP utilization percentages as overall resource utilization measurement, pure MAC implementations have lower resource utilization than DA at II=65 only at II$\ge1024$ onward. On the other hand, the mixed DA/MAC implementation at II=512 saves about $10\%$ under this metric but only at $\sim1/8$ of the DA design's throughput. Hence, when on-chip resources permit, DA designs remain attractive across a broad range of relaxed throughput requirements. We therefore primarily use DA implementations for the SNNs in this work, while supporting MAC implementations for area-constrained applications.

\subsection{Ablation}\label{sec:ablation}

\begin{table}
  \centering
  \caption{Optimization ablation for the SMLP models on XC7Z020.}

  \label{tab:ablation_zynq}

  \setlength{\tabcolsep}{4pt}

  \begin{adjustbox}{max width=\columnwidth,center}
    \begin{threeparttable}
      \begin{tabular}{@{}llrrrrrr@{}}
        \toprule
        \multicolumn{1}{c}{\multirow{2}{*}{Dataset}}
         & \multicolumn{1}{c}{\multirow{2}{*}{Config}}
         & \multicolumn{1}{c}{\multirow{2}{*}{LUT}}
         & \multicolumn{1}{c}{\multirow{2}{*}{FF}}
         & \multicolumn{1}{c}{$F_{\mathrm{max}}$}
         & \multicolumn{1}{c}{Lat.}
         & \multicolumn{1}{c}{\multirow{2}{*}{BRAM36}} & \multicolumn{1}{c}{Dyn.}                                                                                                 \\
         &                                             &                          &       & \multicolumn{1}{c}{[MHz]} & \multicolumn{1}{c}{[ns]} &     & \multicolumn{1}{c}{[mW]} \\
        \midrule
        \multirow{3}{*}{MNIST}
         & Baseline                                    & 5,607                    & 4,761 & 204.3                     & 303.5                    & 0   & 326                      \\
         & + LP                                        & 5,107                    & 4,130 & 207.2                     & 289.6                    & 0   & 300                      \\
         & + LP + TAF                                  & 4,991                    & 4,640 & 184.0                     & 331.5                    & 0   & 325                      \\
        \midrule
        \multirow{3}{*}{SHD}
         & Baseline                                    & 12,458                   & 6,894 & 173.1                     & 161.8                    & 0   & 777                      \\
         & + LP                                        & 12,261                   & 6,202 & 186.5                     & 144.8                    & 0   & 793                      \\
         & + LP + TAF                                  & 10,182                   & 6,964 & 175.4                     & 153.9                    & 0   & 794                      \\
        \midrule
        \multirow{3}{*}{AudioMNIST}
         & Baseline                                    & 7,638                    & 8,785 & 174.8                     & 4,152.7                  & 4.5 & 1,163                    \\
         & + LP                                        & 6,955                    & 7,170 & 182.7                     & 3,934.4                  & 4.5 & 1,044                    \\
         & + LP + TAF                                  & 6,070                    & 4,963 & 194.7                     & 1,633.2                  & 10  & 994                      \\
        \bottomrule
      \end{tabular}
      \begin{tablenotes}[flushleft]\small
        \item LP: LUT packing. TAF: ternary-adder fusion. Rows are cumulative from a baseline with both rewrites disabled. All designs use 0 DSPs.
        \item Configurations correspond to \texttt{no\_ternary\_no\_lut6}, \texttt{no\_ternary}, and \texttt{base}, respectively.
      \end{tablenotes}
    \end{threeparttable}
  \end{adjustbox}

\end{table}

We evaluate LUT packing and ternary-adder fusion on Zynq-7000 using the MNIST SMLP, AudioMNIST, and SHD models. Table~\ref{tab:ablation_zynq} reports the baseline, baseline with LUT6 packing (LP), and LP with ternary-adder fusion (TAF) on the same trained and quantized models. Both transformations preserve bit-exact outputs, so accuracy is omitted.

We find LUT6 packing to be most effective when a projection contains many nonzero weights driven by the binary spikes. LP alone reduces LUT utilization by about $9\%$ for both the MNIST SMLP and AudioMNIST. Since SHD exposes fewer complete six-input packing opportunities, LP has a smaller impact on its resource utilization.

TAF is complementary to LP and is particularly effective for SHD's wider residual adder graph. After LP, it provides a further LUT reduction of approximately $17\%$ for SHD. With both optimizations enabled, the overall LUT reduction is roughly $10$-$20\%$ across the three models. Timing, FF usage, and power do not appear to change monotonically. For AudioMNIST, one pipeline stage is removed after TAF, which reduces $L$ from 5 to 3 and leads to the improved latency.

\begin{figure}
  \centering
  \includegraphics[width=0.95\columnwidth]{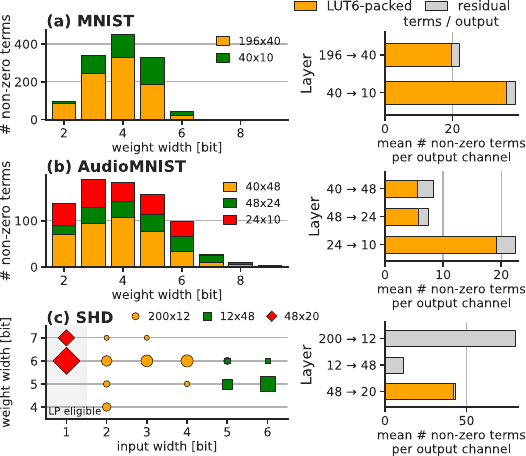}
  \caption{
    Learned precision structure and LUT6 packing in the dense projection layers of the SMLP models.
    The left column shows weight-width histograms for the binary-input MNIST and AudioMNIST models in (a) and (b), and input/coefficient-width pairs for SHD in (c). All nonzero terms in the MNIST and AudioMNIST dense projections have 1-bit inputs and are eligible for LP. In (c), the shaded band marks the eligible terms in the SHD model. The right column splits the mean active terms per output channel into LUT6-packed and residual DA terms for each projection.
  }
  \label{fig:precision_structure}

\end{figure}

We illustrate the cause of the discrepancy in packing efficiency among the three classification tasks in Figure~\ref{fig:precision_structure}. For the MNIST SMLP and AudioMNIST, all dense projections use binary inputs, so all nonzero terms are eligible for packing, where a high packing ratio is observed. In SHD, the $200\!\rightarrow\!12$ and $12\!\rightarrow\!48$ projections use multibit inputs and are thus excluded from the LP algorithm, and only the binary-input $48\!\rightarrow\!20$ readout is eligible. This limits LP's whole-design reach, while the wider signed residual graph creates stronger TAF opportunities for LUT usage reduction.

This ablation demonstrates that our optimization sequence is complementary: Fine-grained QAT creates heterogeneous precision and pruning, LUT packing exploits the surviving binary-spike structure, and distributed arithmetic with ternary fusion optimizes the residual adder graph. Their combined effect reduces resources without changing the trained model outputs.

\section{Conclusions and Future Work}

We presented AQSpike, an open-source, end-to-end path from automatic fine-grained SNN quantization to bit-exact FPGA RTL generation. Across three classification tasks, the four generated XC7Z020 designs, require no DSPs and complete inference in $0.17$-$2~\mu$s. The unrolled ADC2021 autoencoder improves mean AUC over the prior SNN-AE while substantially reducing logic and latency. LUT packing and ternary fusion provide complementary, architecture-dependent resource reductions without changing model outputs. The Spikformer jet classifier based on AQSpike achieves state-of-the-art 82.5\% accuracy and demonstrates the resource tradeoff between distributed arithmetic and time-multiplexed MAC execution across different throughput requirements. Future work includes extending our approach to cover a larger range of applications and to target a greater variety of FPGA platforms.

\section*{Acknowledgement}
Partial support from the United States DoE (grant numbers DE-SC0011925, DE-FOA-0002705), NSF (grant numbers PHY240298, PHY2117997), UK EPSRC (Grants EP/V028251/1, EP/S030069/1, and EP/X036006/1), UKRI (Grant 256), KIAT and AMD is gratefully acknowledged.

\bibliographystyle{ACM-Reference-Format}
\bibliography{main-bibliography}

\end{document}